# Transfer Learning for Photonic Reservoir Computing Using a Semiconductor Laser

Rie Sakamaki, Kazutaka Kanno, Masanobu Inubushi, and Atsushi Uchida, *Senior Member, IEEE*

***Abstract*— Photonic reservoir computing has been demonstrated using a single nonlinear element with time-delayed feedback. However, re-training of the output weights is required when the characteristics of the input data is changed. In this study, we use transfer learning in a photonic reservoir computer based on a semiconductor laser to infer laser dynamics when the system parameters change. We investigate how parameter mismatch and the number of training samples affect inference performance. We compare reservoir computing with and without transfer learning by calculating the normalized mean square error between the inferred and target waveforms. The results show that transfer learning can infer semiconductor laser dynamics when the parameter values differ between the source and target domains. Transfer learning reduces inference error even when the parameter mismatch is substantial. It also achieves lower inference errors with fewer target-domain training samples than conventional reservoir computing. These findings demonstrate the potential of transfer learning for photonic reservoir computing when system parameters are changed and training data are limited.**

## I. INTRODUCTION

NEURAL networks with recurrent connections can retain information about past inputs, making them suitable for time-series processing. Reservoir computing uses a fixed recurrent network to transform the input into a set of dynamical states and trains only the readout weights [1,2]. Physical reservoir computing exploits the dynamics of a physical system to generate these states [3]. In delay-based reservoir computing, a single nonlinear element with delayed feedback provides a set of time-multiplexed virtual nodes [4]. An input mask varies the drive across the virtual nodes, and the readout combines their responses linearly. A laser with delayed optical feedback can serve as the nonlinear element for time-series prediction [5].

This work was supported in part by JSPS KAKENHI (Grant Numbers JP22H05195, JP25H01129) and JST, CREST (Grant Number JPMJCR24R2). *(Corresponding author: Atsushi Uchida).*

Rie Sakamaki, Kazutaka Kanno, and Atsushi Uchida are with the Department of Information and Computer Sciences, Saitama University, 255 Shimo-okubo, Sakura-ku, Saitama City, Saitama 338-8570, Japan (e-mails: rie9-0225@docomo.ne.jp, kkanno@mail.saitama-u.ac.jp, auchida@mail.saitama-u.ac.jp).

Masanobu Inubushi is with the Department of Applied Mathematics, Tokyo University of Science, 1-3 Kagurazaka, Shinjuku-ku, Tokyo 162-8601, Japan (e-mail: inubushi@rs.tus.ac.jp).

Delay-based photonic reservoir computing has been demonstrated with optoelectronic feedback [6,7] and with an all-optical reservoir [8]. Reservoirs based on semiconductor lasers have demonstrated high-speed information processing [9]. Electrically driven phase modulators have also been used in high-speed optoelectronic delay reservoirs [10], and the input can be encoded by modulating the phase of the optical feedback to a semiconductor laser [11].

Photonic reservoir computing has been investigated across a range of architectures, input schemes, and operating conditions [12-21]. Chaotic time series have served as benchmarks for prediction and dynamical reconstruction [22-24]. Reservoir observers can infer unmeasured state variables from partial observations of a chaotic system [25].

Physical reservoir computing is a promising approach for edge computing, where time-series data are processed near sensors with limited computing power, memory, and energy [26,27]. The training procedure typically adjusts only the readout weights. However, the collection of labeled samples, measurement of reservoir states, and calculation of readout weights require considerable computational resources. A smaller training dataset can reduce these demands in practical implementations.

A readout trained under one set of conditions can lose accuracy when the input characteristics change. For example, received optical signals depend on fiber transmission conditions [28], and the relationship between input and target variables can shift as the operation conditions change [29]. The need to collect new labeled samples and retrain the readout after each change can be costly, particularly for resource-constrained edge devices.

Transfer learning uses knowledge acquired in a source domain to improve performance in a target domain with limited training data [30]. In reservoir computing, a readout trained on a large source-domain dataset can be adapted by fitting a regularized correction to its weights using fewer target-domain samples [31]. Related work has explored synchronization-based inference of unobserved variables across chaotic systems that differ in their parameters or dynamics [32].

Transfer learning has also been used in photonic delay-based reservoir computing to infer one Lorenz coordinate from another for a fixed pair of source- and target-domain parameter values [33]. It was also examined whether transfer learning could compensate for parameter drift within the reservoir itself. However, the effect of the magnitude of parameter mismatch in the system under observation on inference accuracy remains unclear. In semiconductor lasers, delayed optical feedback can change the dynamical regime [34]. This raises the question of how accurately the readout can perform reservoir computing as one of the parameter values of the laser generating the input time series varies.

In this study, we numerically investigate transfer learning in a photonic reservoir computer based on a semiconductor laser with optical feedback. We infer the carrier density of a chaotic semiconductor laser model from its optical intensity. We vary the amount of target-domain training data and examine changes in feedback strength in the laser model that generates the input time series and in the reservoir laser itself. We compare the inference error of the adapted readout using transfer learning with those of readouts trained using only source-domain or target-domain data.

## II. SCHEME FOR RESERVOIR COMPUTING AND TRANSFER LEARNING

### *A. Reservoir computing with semiconductor laser*

Figure 1 shows a schematic of photonic reservoir computing using a semiconductor laser with time-delayed feedback. Reservoir computing consists of an input layer, a reservoir layer, and an output layer. The input layer generates an input modulation signal for reservoir computing. The modulation signal is generated by applying a random mask signal to the input signal. The modulation signal is injected into the phase modulator of the reservoir layer. Complex transient dynamics is obtained from the laser, and the temporal waveforms of the laser output are generated. In the output layer, the weighted linear sum of the virtual node states is calculated as the output signal. This scheme can be implemented with one laser and time-delayed feedback loop. Each input sample is held for one feedback delay $\tau$ and multiplied by a four-level mask that changes at intervals of $\theta$. An input scaling factor sets the modulation amplitude. Sampling the resulting laser intensity at the same interval yields the virtual node states used by the linear readout.

The reservoir consists of a semiconductor laser with optical feedback. The Lang-Kobayashi equations of a semiconductor laser with time-delay optical feedback are described as follows [11,35].

$$\frac{dE(t)}{dt} = \frac{1 + i\alpha}{2}\left[\frac{G_N(N(t) - N_0)}{1 + \varepsilon|E(t)|^2} - \frac{1}{\tau_p}\right]E(t) + \kappa E^{fb}(t, \tau) + \xi(t), \tag{1}$$

$$\frac{dN(t)}{dt} = J - \frac{N(t)}{\tau_s} - \frac{G_N(N(t) - N_0)}{1 + \varepsilon|E(t)|^2}|E(t)|^2, \tag{2}$$

where $E(t)$ is the complex electric-field amplitude; $N(t)$ is the carrier density; $J$ is the injected current, which is normalized by the lasing threshold current ($J = j \cdot J_{th}$). White Gaussian noise $\xi(t)$ is added into Eq. (5). The laser intensity $I(t) = |E(t)|^2$ is used for the reservoir response signal. Table I shows the parameter values of the semiconductor laser used in the numerical simulations. The feedback coefficient $\kappa$ in Eq. (1) is related to the feedback strength $r_3$ by $\kappa = (1 - r_2^2)r_3/(r_2 \tau_{in})$ [34], where $r_2$ is the reflectivity of the internal laser cavity and $\tau_{in}$ is the optical round-trip time in the internal laser cavity. The parameter values used for the reservoir laser are summarized in Table I.

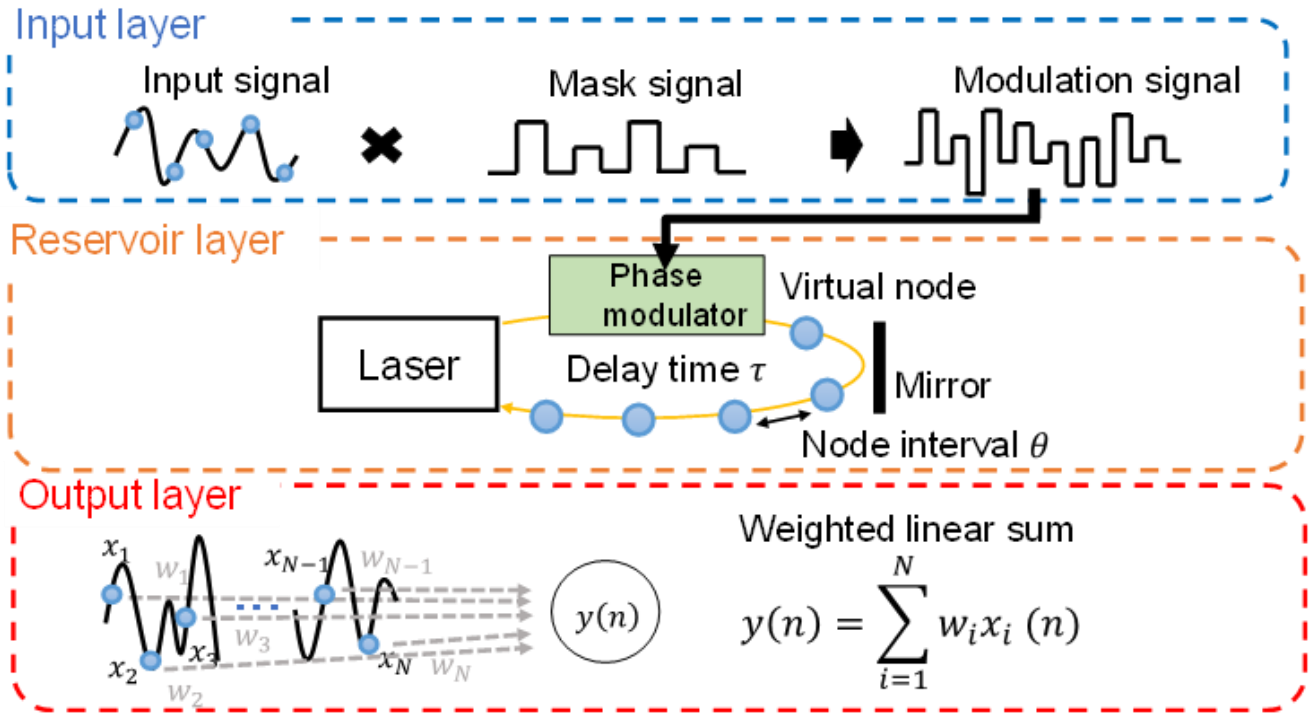

**Fig. 1.** Schematic for reservoir computing.

TABLE I
PARAMETER VALUES USED FOR RESERVOIR LASER

| Parameter | Symbol | Value |
| --- | --- | --- |
| Gain coefficient | $G_N$ | $8.40 \times 10^{-13}$ $m^3$ $s^{-1}$ |
| Carrier density at transparency | $N_0$ | $1.40 \times 10^{24}$ $m^{-3}$ |
| Injection current at threshold | $J_{th}$ | $9.892 \times 10^{32}$ $m^{-3}$ $s^{-1}$ |
| Normalized injection current | $j$ | 2.0 |
| Photon lifetime | $\tau_p$ | $1.927 \times 10^{-12}$ s |
| Carrier lifetime | $\tau_s$ | $2.04 \times 10^{-9}$ s |
| Linewidth enhancement factor | $\alpha$ | 3.0 |
| Optical wavelength | $\lambda$ | $1.537 \times 10^{-6}$ m |
| Gain saturation coefficient | $\epsilon$ | $2.5 \times 10^{-23}$ |
| Feedback delay time | $\tau$ | 100.0 ns |
| Virtual-node spacing | $\theta$ | 0.1 ns |
| Number of virtual nodes | $N$ | 600 |
| Laser facet reflectivity | $r_2$ | 0.556 |
| External mirror reflectivity (Feedback strength) | $r_3$ | 0.018 |
| Internal cavity round-trip time | $\tau_{in}$ | 8.0 ps |

The input signal is modulated by a mask signal. The phase of the reservoir laser is modulated by the input signal with the mask signal, which is known as the phase modulation scheme [11] and is expressed as,

$$E^{fb}(t, \tau) = E(t - \tau)\exp(-i[\omega\tau + \pi s(t)]), \tag{3}$$

where $E^{fb}(t, \tau)$ is the optical feedback with phase modulation. $s(t)$ is the modulation signal, $\tau$ is the feedback delay time, and $\omega\tau + \pi s(t)$ is the phase shift. The angular optical frequency of the laser $\omega$ is calculated from $\omega = 2\pi c/\lambda$ with the laser wavelength $\lambda$.

We set the feedback delay time of 100.0 ns and the virtual node spacing of 0.1 ns. We use 600 nodes for reservoir computing, which is selected from the first part of the feedback delay time (corresponding to 60.0 ns), and the rest of the nodes are discarded.

### *B. Dynamics of semiconductor laser*

As a task for transfer learning, we infer one dynamics generated at one parameter value using that generated at another parameter value in the semiconductor laser with optical feedback. Here, we change the feedback strength $r_3$. Table II summarize the parameter values used for generating input and target temporal waveforms in a semiconductor laser with optical feedback.

Figure 2 shows examples of the temporal waveforms when $r_3$ is set to 0.0174 and 0.0146 in the laser. To generate the input and target time series, we set the normalized injection current of $j = 1.11$, and the feedback delay time of $\tau = 1.501$ ns. In Fig. 2, the upper trace in each panel is the optical intensity $I(t)$ used as an input signal, and the lower trace is the carrier density $N(t)$ that the readout is trained as an output signal to infer at the same time. The two temporal waveforms look similar.

Figure 3 shows the bifurcation diagram as a function of $r_3$. Chaotic dynamics are generated in both $r_3 = 0.0174$ and 0.0146. The bifurcation diagram in Fig. 3 shows transitions from steady state through periodic and quasiperiodic oscillations to chaos as the feedback strength increases. Windows of steady or periodic behavior appear several times between chaotic regions.

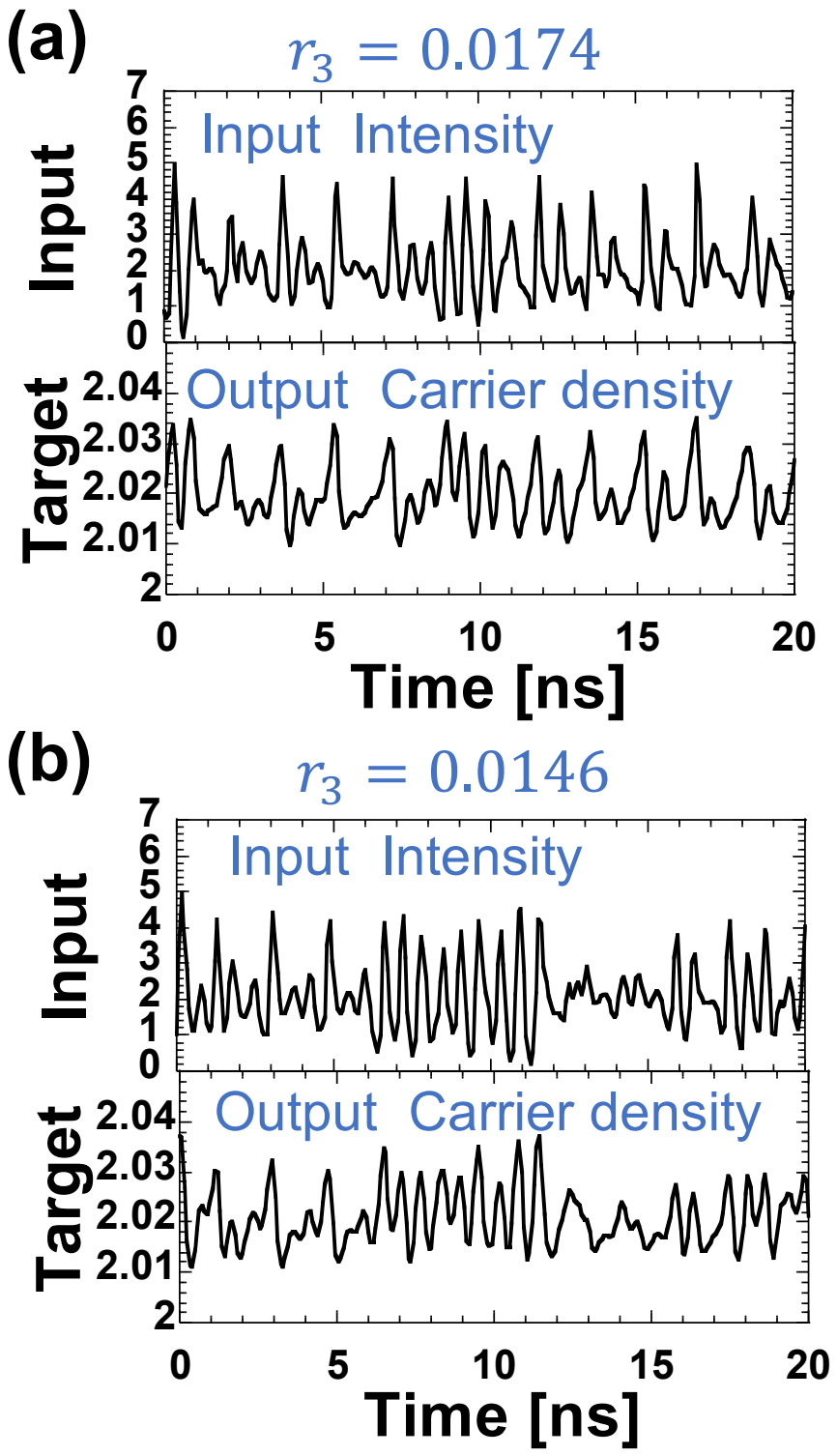

**Fig. 2.** Temporal waveforms of optical intensity (input signal) and carrier density (output signal) of the semiconductor laser with optical feedback. Feedback strengths are set to (a) $r_3 = 0.0174$ and (b) $r_3 = 0.0146$.

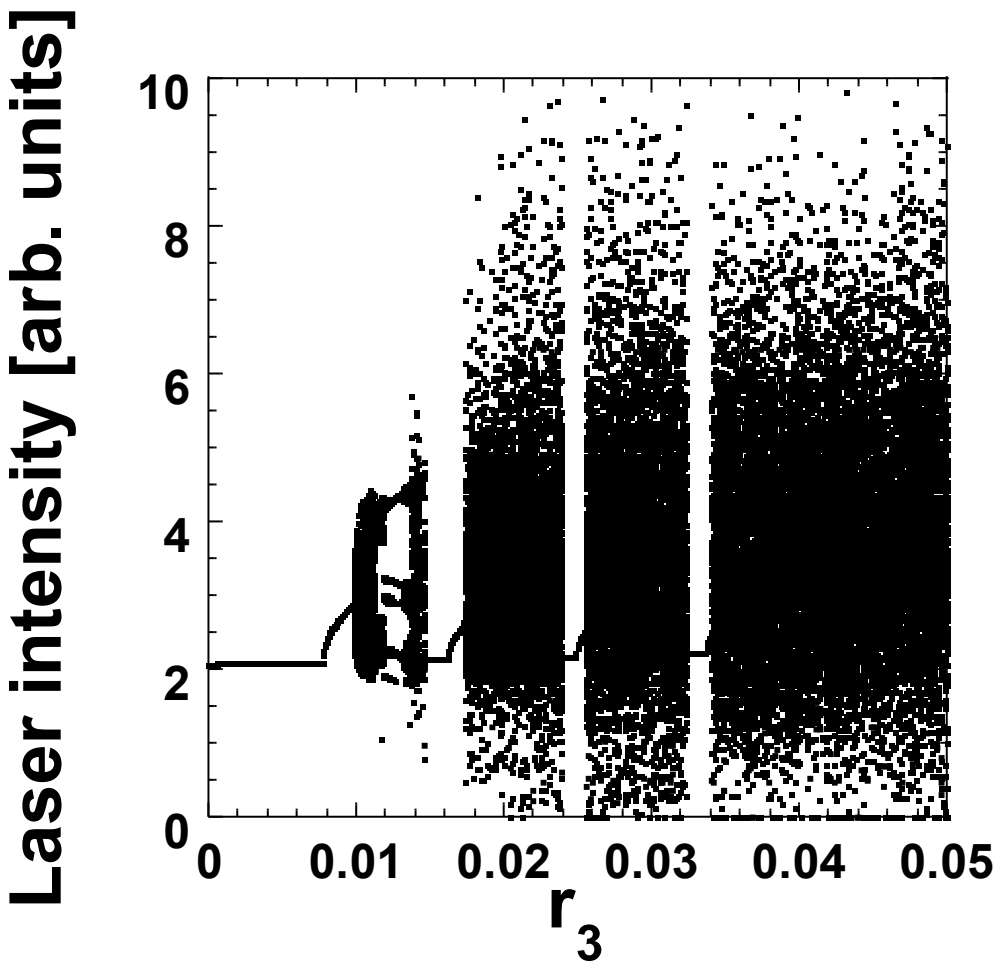

**Fig. 3.** Bifurcation diagram of the laser intensity as a function of the feedback strength $r_3$.

### *C. Transfer learning*

We consider the situation where one of the parameter values of the input laser signal is changed after training. Transfer learning is useful to correct the output weights when the input characteristics is changed. Transfer learning consists of two domains, which are source and target domains [31], as shown in Fig. 4. In the source domain, we use the input signal of the semiconductor laser model with $r_3 = 0.0174$. We train the output weights $w^S$ of the source domain of reservoir computing using 30000 training data. On the contrary, in the target domain, we change the value of $r_3$ and use the input signal with $r_3 = 0.0146$. We train the correction weights $\delta w$ using only 100 data. The correction weights $\delta w$ are determined to minimize the following equation [31].

$$
\begin{aligned}
\varepsilon(\delta w) = &\left\langle \left( v'(t) - \sum_{i=1}^{N} (w_i^S + \delta w_i) r'_i(t) \right)^2 \right\rangle_{T'_L} \\
&+ \mu \|\delta w\|^2
\end{aligned}
\tag{4}
$$

Here, $v'(t)$ is the target carrier density at time $t$, $r'_i(t)$ is the state of virtual node $i$ in the target domain, and $w_i^S$ is the corresponding source-domain readout weight. The brackets denote averaging over the target-domain training samples $T'_L$, and $\mu$ is the transfer rate.

The output of transfer learning is obtained from the weighted linear sum of the virtual node states using the weights of $w^S + \delta w$. We evaluate the performance of transfer learning to infer the carrier density by using the input optical intensity after parameter change ($r_3 = 0.0146$).

As illustrated in Fig. 4, the target-domain training adjusts the source readout by fitting the residual between the target carrier density and the output of the source readout on target-domain node states. The transfer rate $\mu$ penalizes the squared magnitude of the correction weights $\delta w$, controlling how far the adapted readout can move from the source readout.

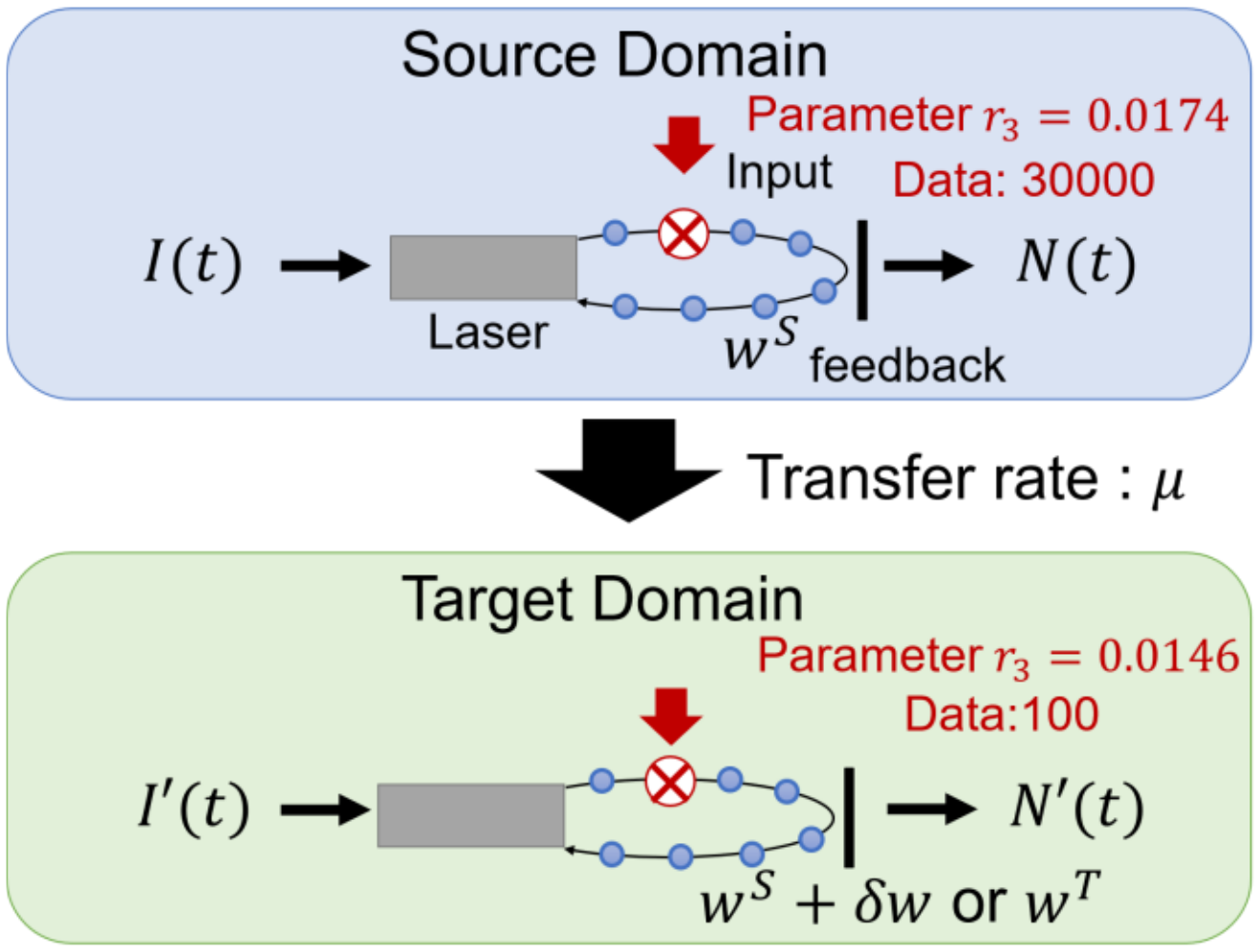

**Fig. 4.** Schematic for transfer learning. In the source domain, 30000 data of the input signal generated from the laser with $r_3 = 0.0174$ is used for training the output weights. In the target domain, only 100 data of the input signal generated from the laser with $r_3 = 0.0146$ is used for re-training the output weights.

## III. NUMERICAL RESULTS

### *A. Time-series inference task*

We show the numerical results of our transfer learning scheme. The dynamics of laser intensity is used as an input signal, and the dynamics of carrier density is inferred from the laser intensity as an output signal.

The performance of the inference is evaluated by using the normalized mean square error (NMSE) as follows.

$$\text{NMSE} = \frac{1}{L} \sum_{n=1}^{L} \frac{\left(y(n) - \hat{y}(n)\right)^2}{var(y)}, \tag{5}$$

where $L$ is the number of data points, $y(n)$ is the target signal, and $\hat{y}(n)$ is the predicted signal. A smaller NMSE indicates higher performance.

Figure 5(a) shows the temporal waveforms of the inference of the carrier density using only the weight $w^T$ of the target domain. Figure 5(b) shows the inference using only the weight $w^S$ of the source domain. Figure 5(c) shows the inference using the weight $w^S + \delta w$ for transfer learning. The black, red, and blue lines indicate the temporal waveform of the target signal, the inferred temporal waveform, and the error between them, respectively. We use the transfer rate of $\mu = 110$, and the ridge parameter of $\lambda = 3.9$. All three methods reproduce the main features of the target waveform. The error trace shows the residual at each time point. The value of NMSE is 0.0312 for transfer learning, and the smallest error is obtained using transfer learning. Therefore, we succeed in performing transfer learning when the parameter value of the semiconductor laser model is changed between the target and source domains.

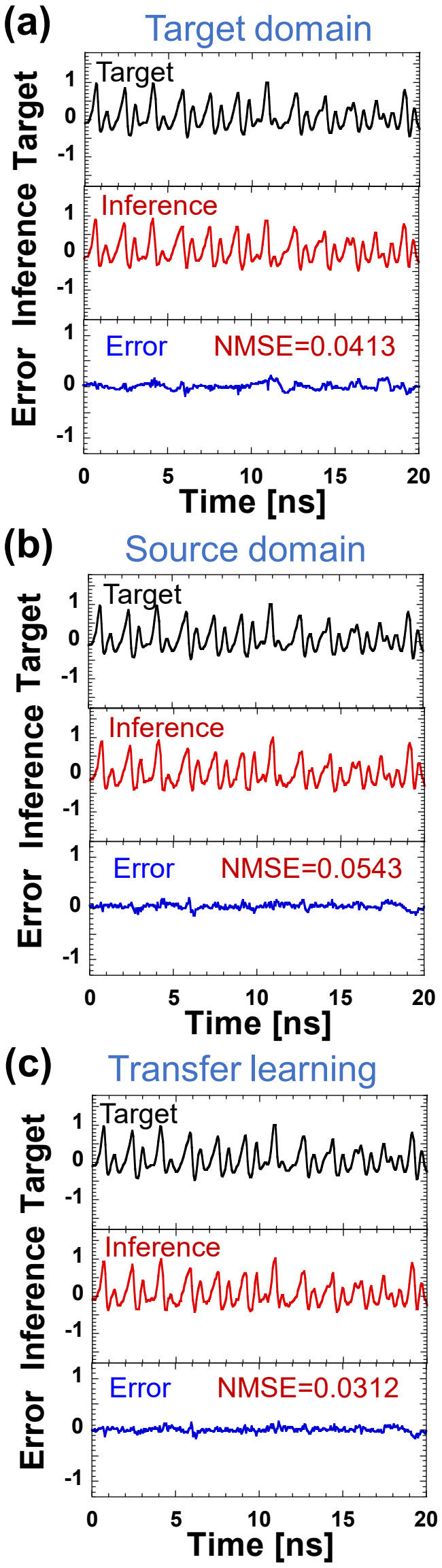

**Fig. 5.** Time series inference task. (a) Only target-domain, (b) only source-domain, and (c) transfer-learning results.

### *B. Parameter optimization of transfer learning*

Next, we investigate the inference error when the transfer rate $\mu$ is changed, as shown in Fig. 6(a). We set the parameter $r_3$ of 0.0174 for the source domain, and 0.0146 for the target domain. For the parameter sweeps in Fig. 6, the input scaling coefficient is set to $\gamma = 0.3$. We use the number of training samples used for the NMSE sweep is 30,000 in the source domain and 1,000 in the target domain. The black line in Fig. 6(a) represents the result of transfer learning, the red dashed line represents the result of inference using the weights of the target domain $w^T$ only, and the blue dashed line represents the result of inference using the weight of the source domain $w^S$ only. The NMSE of transfer learning matches that of target domain for a small transfer rate $\mu$ by comparing the black and red dashed lines. On the contrary, the NMSE of transfer learning matches that of source domain for a large $\mu$ by comparing the black and blue dashed lines. In fact, the smallest NMSE of transfer learning is obtained at an intermediate transfer rate ($\mu = 10$). Therefore, the transfer rate needs to be optimized to obtain better performance of transfer learning.

Figure 6(b) shows that the magnitude of the correction weights $\|\delta w\|$ by changing $\mu$. The value of $\|\delta w\|$ decreases as $\mu$ increases. A large $\mu$ suppresses the adaptation, so the readout approaches the source-only readout. The intermediate minimum in Fig. 6(a) occurs near $\mu = 10$.

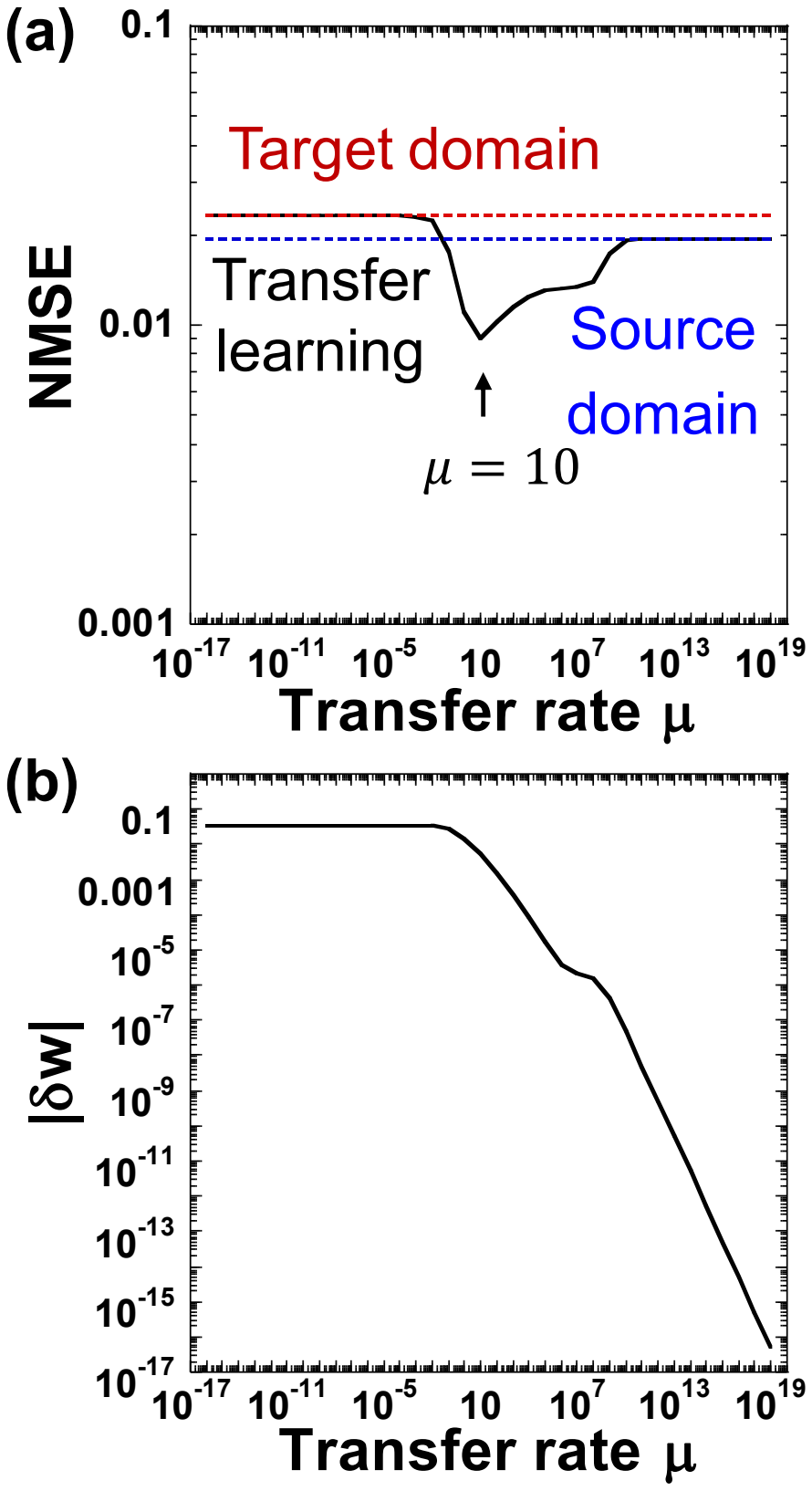

**Fig. 6.** (a) Normalized mean square error (NMSE) as a function of the transfer rate $\mu$ using the output weights of target domain only (red dashed line), source domain only (blue dashed line), and transfer learning (black solid line). (b) magnitude of the correction weights $\|\delta w\|$ as a function of $\mu$.

Next, we change the amount of training data in the target domain and investigate the performance of transfer learning. Figure 7 shows the change in NMSEs by varying the amount of training data in the target domain. The transfer rate and the ridge parameter of the target-only readout are fixed at $\mu = 10$ and $\lambda = 0.9$, respectively. The black line represents NMSEs in the target domain with the transfer-learning weights $w^S+\delta w$, the red line represents NMSEs using the target-domain weights $w^T$ only, and the blue line represents NMSEs using the source-domain $w^S$ only. When the amount of training data is small, the inference using transfer learning shows a smaller error than those using target domain only and source domain only. On the contrary, when the amount of training data is large, the inference error using transfer learning approaches the inference error using target domain only. Therefore, transfer learning is effective with small amount of training data. The transfer-learning error remains low even only using 10 data in the target domain. One possible explanation is that the chaotic oscillation at $r_3 = 0.0146$ is close to quasiperiodic and it is easier to infer the data than fully chaotic time series.

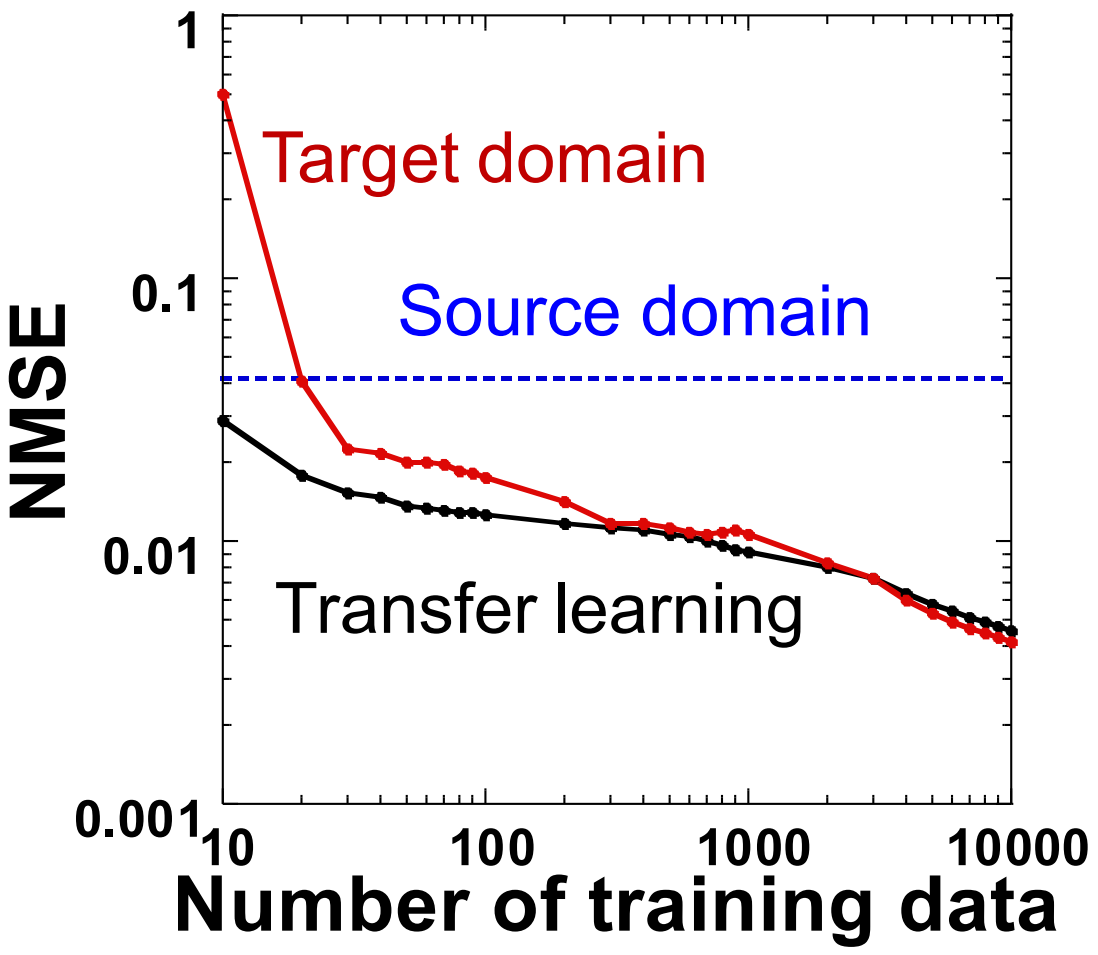

**Fig. 7.** Normalized mean square error (NMSE) as a function of the number of training data in the target domain. The output weights of target domain only (red line), source domain only (blue line), and transfer learning (black line) are used.

### *C. Tolerance of transfer learning against parameter mismatch*

In this subsection, we investigate the tolerance of transfer learning against parameter mismatch. First, we investigate the range of parameter mismatch for transfer learning by varying the parameter $r_3$ of the target signals used for inference in the target domain.

Figure 8 shows the feedback strength of the laser model that generates the target waveforms from $r_3 = 0.020$ to 0.060. The transfer rate and the target-only ridge parameter are optimized separately at each setting. The parameter at the source domain is fixed at $r_3 = 0.020$. The parameter at the target domain is varied. The number of data in the target domain is set to 100. The black line represents the result using the transfer-learning weights $w^S+\delta w$, the red line represents the result of inference using only the target-domain weights $w^T$, and the blue line represents the result of inference using only the source-domain weights $w^S$. When $r_3$ is close to 0.020, the NMSEs of the transfer learning is similar to those of the source domain. The NMSEs becomes worse when $r_3$ of the target domain is apart from the parameter matching condition $r_3 = 0.020$. However, the NMSE of transfer learning is smaller than that of the source and target domains when $r_3$ is apart from 0.020. The transfer-learning NMSE increases gradually with parameter mismatch and stays below the target-only NMSE over the wide range in Fig. 8. Transfer learning is effective when the parameter value of the target domain is close to that of the source domain.

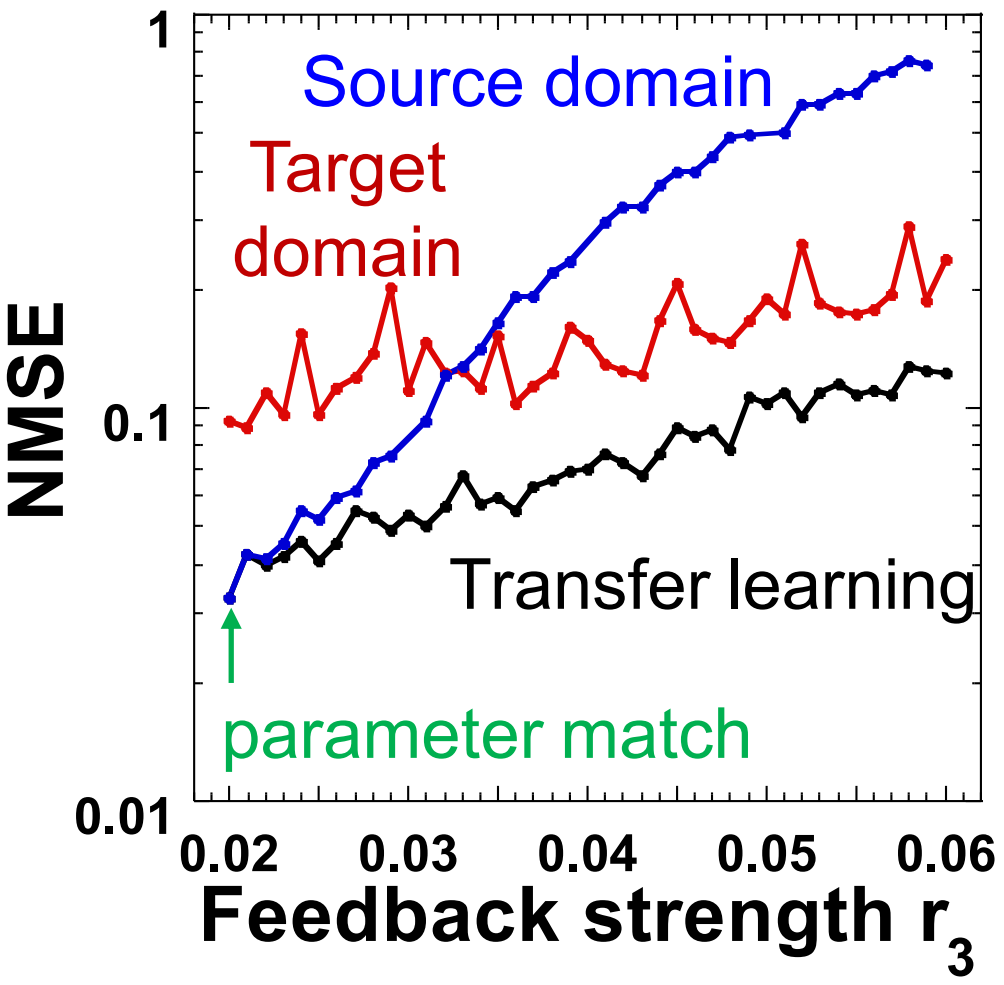

**Fig. 8.** Normalized mean square error (NMSE) as a function of the feedback strength $r_3$ of the target signal used for inference in the target domain. Results of target domain only (red line), source domain only (blue line), and transfer learning (black line) are shown. The green arrow indicates the parameter matching condition between the source and target domain of the target signals.

Next, we change the parameter mismatch of the reservoir laser used in the source and target domains. Figure 9 examines changes in the feedback strength $r_3$ of the reservoir laser. The intensity and carrier-density time series are generated at a fixed $r_3 = 0.0174$ in both domains. The feedback strength of the reservoir laser is fixed at $r_3 = 0.018$ in the source domain and is swept from 0.011 to 0.025 in the target domain. With 100 target-domain training samples, transfer learning gives an NMSE below 0.1 from 0.013 to 0.021. In addition, transfer learning shows lower NMSE than target domain only and source domain only below $r_3 = 0.021$. From there result, transfer learning is robust against parameter mismatch of the reservoir laser between the source and target domains.

## IV. CONCLUSION

We numerically demonstrated transfer learning for photonic reservoir computing using a semiconductor laser. The carrier-density dynamics can be inferred from optical intensity after a change in the feedback strength of the target signal. We succeeded in applying readout transfer to the inference of an unobserved laser state variable and evaluating how changes in the signal-generating laser and in the reservoir affect the inference. The readout retains the source-domain weights and learns a regularized correction from target-domain samples.

When the feedback strength of the signal-generating laser changed, transfer learning was achieved with an NMSE of 0.0312. The training-size sweep showed an advantage over target-only training with only 10 target-domain samples. When the feedback strength of the target signal was changed, transfer learning kept the NMSE below 0.1. Transfer learning was also effective when the parameter of the reservoir laser was changed in the source and target domains.

These results quantify the benefit of re-using a trained readout for an inference task when target data at the new operating condition are scarce.

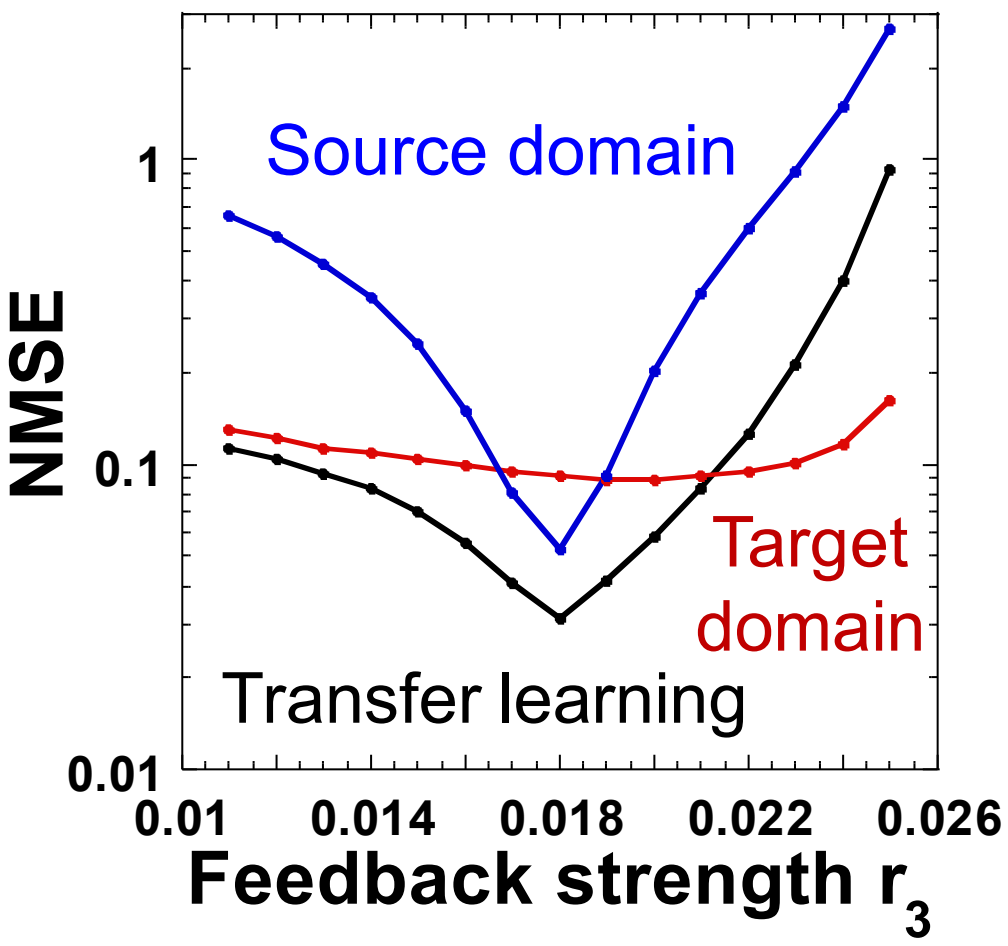

**Fig. 9.** Normalized mean square error (NMSE) as a function of the feedback strength $r_3$ of the reservoir laser in the target domain. The feedback strength of the reservoir laser in the source domain is fixed at $r_3 = 0.018$. Results of target domain only (red line), source domain only (blue line), and transfer learning (black line) are show.

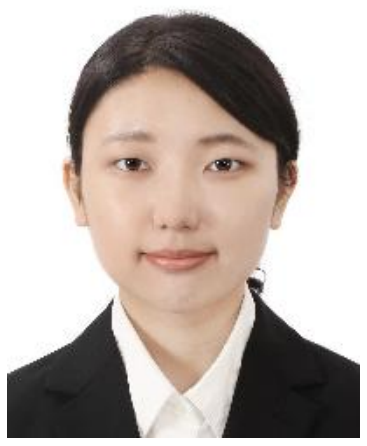

**Rie Sakamaki** received the B.E. and M.E. degrees in Information and Computer Sciences from Saitama University, Saitama, Japan, in 2021 and 2023, respectively.

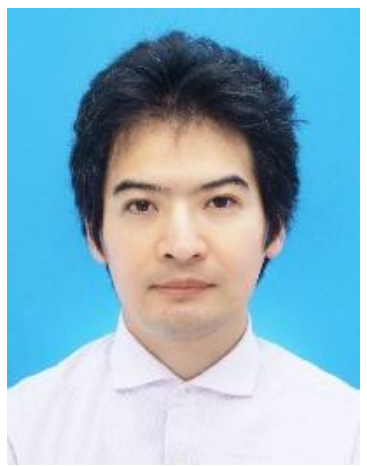

**Kazutaka Kanno** received the B.E., M.E., and Ph.D. degrees in Information and Computer Sciences from Saitama University, Saitama, Japan, in 2009, 2011, and 2014, respectively. In 2014, he joined the Department of Electronics Engineering and Computer Science, Fukuoka University, Fukuoka, Japan, as an Assistant Professor. In 2018, he joined the Department of Information and Computer Sciences, Saitama University, Saitama, Japan, as an Assistant Professor, where he has been an Associate Professor since 2023.

His research interests include nonlinear laser dynamics and its applications in photonic computing.

Dr. Kanno is a member of the Institute of Electronics, Information and Communication Engineers of Japan, the Japan Society of Applied Physics, and the Laser Society of Japan.

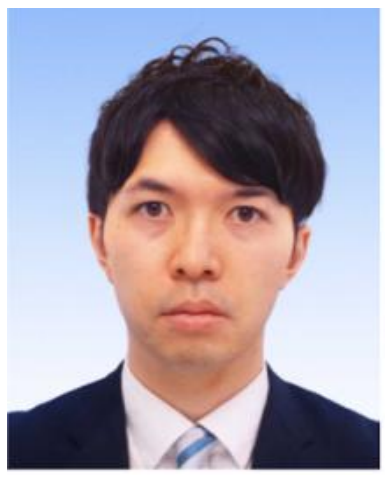

**Masanobu Inubushi** received the B.Eng. degree in mechano-aerospace engineering from Tokyo Institute of Technology, Tokyo, Japan, in 2008, and the M.Sc. and Ph.D. degrees in mathematics from Kyoto University, Kyoto, Japan, in 2010 and 2013, respectively. From 2013 to 2018, he was a Researcher with NTT Communication Science Laboratories, Japan. From 2018 to 2021, he was an Assistant Professor with the Graduate School of Engineering Science, Osaka University, Japan. Since 2021, he has been an Associate Professor with the Department of Applied Mathematics, Tokyo University of Science, Tokyo, Japan. He was a Visiting Scholar with the Department of Applied Mathematics and Theoretical Physics, University of Cambridge, Cambridge, U.K., from 2024 to 2025.

His research interests include dynamical systems theory, chaos and synchronization, reservoir computing, data assimilation, and data-driven modelling of nonlinear dynamics.

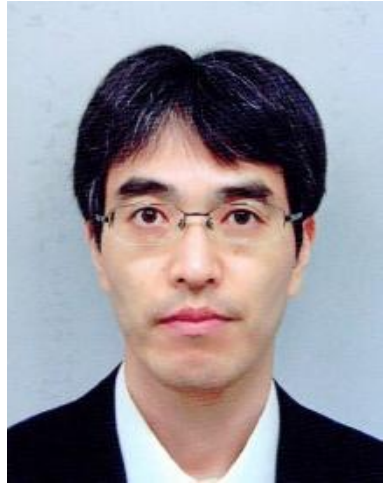

**Atsushi Uchida** (Senior Member, IEEE) received the B.S., M.S., and Ph.D. degrees in electrical engineering from Keio University, Yokohama, Japan, in 1995, 1997, and 2000, respectively. In 2000, he joined the Department of Electronics and Computer Systems, Takushoku University, Tokyo, Japan, where he was a Research Associate. He was a Visiting Researcher with the ATR Adaptive Communications Research Laboratories, Kyoto, Japan, from 2001 to 2002. He was a JSPS Postdoctoral Fellow with the University of Maryland, College Park, USA, from 2002 to 2004. He was a Lecturer with the Department of Electronics and Computer Systems, Takushoku University, Tokyo, Japan, from 2005 to 2008. He was an Associate Professor with the Department of Information and Computer Sciences, Saitama University, Saitama, Japan, from 2008 to 2015. Since 2015, he has been a Professor with the Department of Information and Computer Sciences, Saitama University, Saitama, Japan.

He is currently working on synchronization of chaotic lasers and their applications for optical secure communications, secure key generation using chaotic lasers for cryptography, fast physical random number generation using chaotic lasers, reservoir computing using complex photonics, photonic decision making, and synchronization of chaos and consistency in nonlinear dynamical systems.

Dr. Uchida is a Senior Member of Optica and the Laser Society of Japan. He is a member of the American Physical Society, the Institute of Electronics, Information, and Communication Engineers of Japan, the Japan Society of Applied Physics, and the Optical Society of Japan.